\documentclass[conference,compsoc]{IEEEtran}

\ifCLASSOPTIONcompsoc
  \usepackage[nocompress]{cite}
\else
  \usepackage{cite}
\fi

\usepackage{xspace}
\usepackage{graphicx}
\usepackage{amsmath,amssymb}
\usepackage{booktabs}
\usepackage{multirow}
\usepackage{tabularx}
\usepackage{xcolor}
\usepackage{url}
\usepackage{microtype}
\usepackage{enumitem}

\newcommand{\method}{TokenSniffer}

\newcommand{\mypara}[1]{\noindent{\bf {#1}.}\xspace}

\begin{document}
\title{Sniffing Large Language Models Over the Air}

\author{
\IEEEauthorblockN{Yong Huang\textsuperscript{1},
Shubao Sun\textsuperscript{1},
Xiaohan Hao\textsuperscript{1},
Zifan Peng\textsuperscript{2},
and Chao Lin\textsuperscript{3}}
\IEEEauthorblockA{\textsuperscript{1}\,Zhengzhou University\\
\textsuperscript{2}\,The Hong Kong University of Science and Technology (Guangzhou)\\
\textsuperscript{3}\,Nanjing University of Aeronautics and Astronautics}
\IEEEauthorblockA{\upshape\texttt{yonghuang@zzu.edu.cn, sunshubao239@gmail.com, xhhaozhk@163.com}\\
\upshape\texttt{zpengao@connect.hkust-gz.edu.cn, chaolin@nuaa.edu.cn}}
}

\maketitle

\begin{abstract}
Recent works show that packet sizes and timing can reveal parts of a large language model (LLM) response or the topic of a conversation, even when the traffic is encrypted. Existing attacks operate on IP packets, on TLS records, or on the per-token timing of a stream. We propose TokenSniffer, a passive attack that detects LLM usage, identifies the model and the provider, and recognizes the task category from encrypted 802.11 frames, without access to the user's device or to the Wi-Fi credentials. Through theoretical and experimental analysis, we find that each LLM service imprints its response-chunking policy on frame length and its sending pacing on frame inter-arrival time; both fingerprints survive MAC-layer encryption and vary with the model, provider, and the task.

TokenSniffer first employs LightGBM to distinguish LLM traffic from ordinary applications. It then uses a multi-scale gated temporal encoder with masked attention pooling to identify the model and provider, which we call the deployment, and sends each detected LLM sample to the task recognizer trained for that deployment. We augment the training samples of each task recognizer and train them with a combined cross-entropy and weighted supervised contrastive loss. We train TokenSniffer on 70,884 LLM sessions covering nine model deployments. The LLM usage detector and the deployment classifier achieve macro-F1 scores of 95.15\% and 89.05\%, and task recognition reaches 62.68\%. TokenSniffer is resilient to many practical impact factors. Finally, potential countermeasures are proposed to mitigate this new attack.
\end{abstract}

\IEEEpeerreviewmaketitle

\section{Introduction}
\label{sec:introduction}

Large language model (LLM)-based assistants are increasingly used for programming, document writing, research, and personal advice, with users routinely entrusting them with source code, drafts, and unpublished ideas~\cite{kumar2024llmsurvey}.
Most commercial LLMs, including ChatGPT, Claude, Gemini, and DeepSeek, are cloud-hosted. Consequently, prompts and responses are transmitted over the Internet, generating traffic traces that reflect uplink requests and downlink token delivery.
Protocols such as Transport Layer Security (TLS) and Quick UDP Internet Connections (QUIC) protect the contents of prompts and responses.
Packet sizes and timing can still reveal parts of a response, conversation topics, or the language requested for translation~\cite{weiss2024prompt,li2026length,mcdonald2025whisper,carlini2024remote,zhang2024time}.

Existing studies on LLM traffic inference require access to TLS records, Internet Protocol (IP) packets, or token timestamps.
Weiss et al.~\cite{weiss2024prompt} and PromptEcho~\cite{li2026length} measure encrypted message sizes and the sizes of TLS records carrying groups of output tokens, respectively.
An observer can measure these sizes from traffic captured on the network path or on the user device.
In their passive attack, Carlini and Nasr~\cite{carlini2024remote} measure response timing in encrypted network traffic.
Time Will Tell~\cite{zhang2024time} estimates output token counts from response timing and combines those estimates with encrypted request and response lengths to infer properties such as the target language of a translation.
Whisper Leak~\cite{mcdonald2025whisper} uses TLS record sizes and inter-arrival times to infer whether a conversation concerns a given topic.
AgentPrint~\cite{zhang2025agentprint} counts packets and bytes in each direction across time windows to identify the agent a user accesses.
LLMs Have Rhythm~\cite{alhazbi2025rhythm} uses token timestamps or packet sizes and timing to identify the model.
Table~\ref{tab:comparison} summarizes these access requirements.

\begin{table}[t]
\centering
\caption{Access requirements for LLM traffic inference ($\bullet$~required, $\circ$~not~required).
Left to right, (1)~frame/packet/token sizes or timings, (2)~IP packet metadata, (3)~traffic or output known to come from LLM use, (4)~TLS record/QUIC payload lengths, and (5)~token timestamps.}
\label{tab:comparison}
\newcommand{\accessdot}[1]{\makebox[1.4em][c]{\scalebox{1.65}{$#1$}}}
\begin{tabular}{@{}llc@{}}
\toprule
Layer & Work & Required Access \\
\midrule
Application & \cite{alhazbi2025rhythm} &
\accessdot{\bullet}\accessdot{\circ}\accessdot{\bullet}\accessdot{\circ}\accessdot{\bullet} \\
Transport & \cite{weiss2024prompt,li2026length,mcdonald2025whisper} &
\accessdot{\bullet}\accessdot{\bullet}\accessdot{\bullet}\accessdot{\bullet}\accessdot{\circ} \\
Network & \cite{carlini2024remote,zhang2024time,alhazbi2025rhythm,zhang2025agentprint} &
\accessdot{\bullet}\accessdot{\bullet}\accessdot{\bullet}\accessdot{\circ}\accessdot{\circ} \\
\midrule
802.11 Link & \textbf{\method{} (ours)} &
\accessdot{\bullet}\accessdot{\circ}\accessdot{\circ}\accessdot{\circ}\accessdot{\circ} \\
\bottomrule
\end{tabular}
\end{table}

\textit{What can encrypted Wi-Fi frames alone reveal about a user's LLM activity?}
To investigate this, we study a passive side-channel attack against LLM interactions over Wi-Fi.
Specifically, we consider users accessing cloud-hosted LLM services over Wi-Fi in everyday settings, such as homes and offices.
An adversary within radio range, such as a nearby colleague or neighbor, can passively capture encrypted IEEE 802.11 frames exchanged between the user's device and the Wi-Fi access point using a monitor-mode receiver.
The adversary neither needs access to the user device nor needs to join the Wi-Fi network or obtain its credentials.
The attack requires no traffic decryption, injection, or disruption.

However, this setting introduces three main challenges.
\textbf{(1) frame measurements only.} Although 802.11 medium access control (MAC) headers expose link-layer addresses and frame-control information, encryption protects the IP and transport headers and application data inside the frame bodies.
An external observer can measure frame direction, length, and timing without directly seeing the IP flows or token timestamps used by existing methods.
Even for the same task, frame sizes and timing can vary when the model or provider changes, making it harder to train one task recognizer for all deployments.
\textbf{(2) missed frames and timing shifts.} Contention for airtime changes when frames arrive, the receiver can miss frames, and capture can start at different points in an interaction.
The same interaction can therefore produce different sequences of captured frames.
\textbf{(3) fewer training samples per deployment.} Splitting the training data by model and provider leaves fewer labeled examples of each task for each recognizer.

We introduce \method{}, a passive system that infers LLM usage, model deployment, and task category from the directions, lengths, and timings of encrypted 802.11 frames.
A prompt adds uplink frames, and a streamed response adds downlink frames whose lengths and gaps the receiver can measure.
Using only \textbf{frame measurements}, \method{} first employs LightGBM to detect LLM usage among ordinary application traffic, then uses a multi-scale gated temporal encoder with masked attention pooling to identify the model and provider, and finally sends each detected LLM sample to that deployment's task recognizer.
Each recognizer learns to distinguish tasks within its own deployment.
To account for \textbf{missed frames and timing shifts}, we augment the training samples by changing gaps between frames, dropping frames, or shifting the starting frame.
With \textbf{fewer training samples per deployment}, we train each task recognizer with cross-entropy and weighted supervised contrastive losses.
The contrastive loss encourages similar representations for samples of the same task and dissimilar ones for samples of different tasks.

We implement \method{} and test all three inference stages on independently collected encrypted Wi-Fi captures. In a practical scenario, a nearby observer, such as a colleague or neighbor within radio range of a Wi-Fi access point (AP), passively captures encrypted 802.11 frames exchanged between a user's device and the AP while the user accesses cloud-hosted LLM services over Wi-Fi for tasks such as coding, writing, or reasoning. Based solely on the captured frame directions, lengths, and arrival times, \method{} infers whether the user is interacting with an LLM, identifies the model deployment, and recognizes the task category, without accessing the user's device or joining the Wi-Fi network. We further discuss potential countermeasures, including frame-size obfuscation, token batching, and traffic shaping, to mitigate the identified information leakage. The main contributions are summarized as follows.

\begin{itemize}[leftmargin=*]
\item Our passive attack infers LLM usage, model deployment, and task categories from encrypted 802.11 frames without accessing the device or joining its Wi-Fi network.

\item We train a task recognizer for each model and provider combination and route each detected LLM sample to the recognizer for its predicted deployment.
We train the recognizers with weighted supervised contrastive learning on samples with perturbed frame gaps, missing frames, or shifted starting points.

\item We train \method{} on 70,884 LLM sessions across nine deployments and evaluate it on an independently collected test set.
It achieves 95.15\% accuracy for LLM usage detection, 89.36\% for deployment classification, and 62.68\% task macro-F1 when each stage consumes the label predicted by the previous one.
On the same test samples, the deployment-specific design improves task macro-F1 by 14.60 percentage points over a single recognizer trained on all deployments.
\end{itemize}

\begin{figure}[t]
    \centering
    \includegraphics[width=\linewidth]{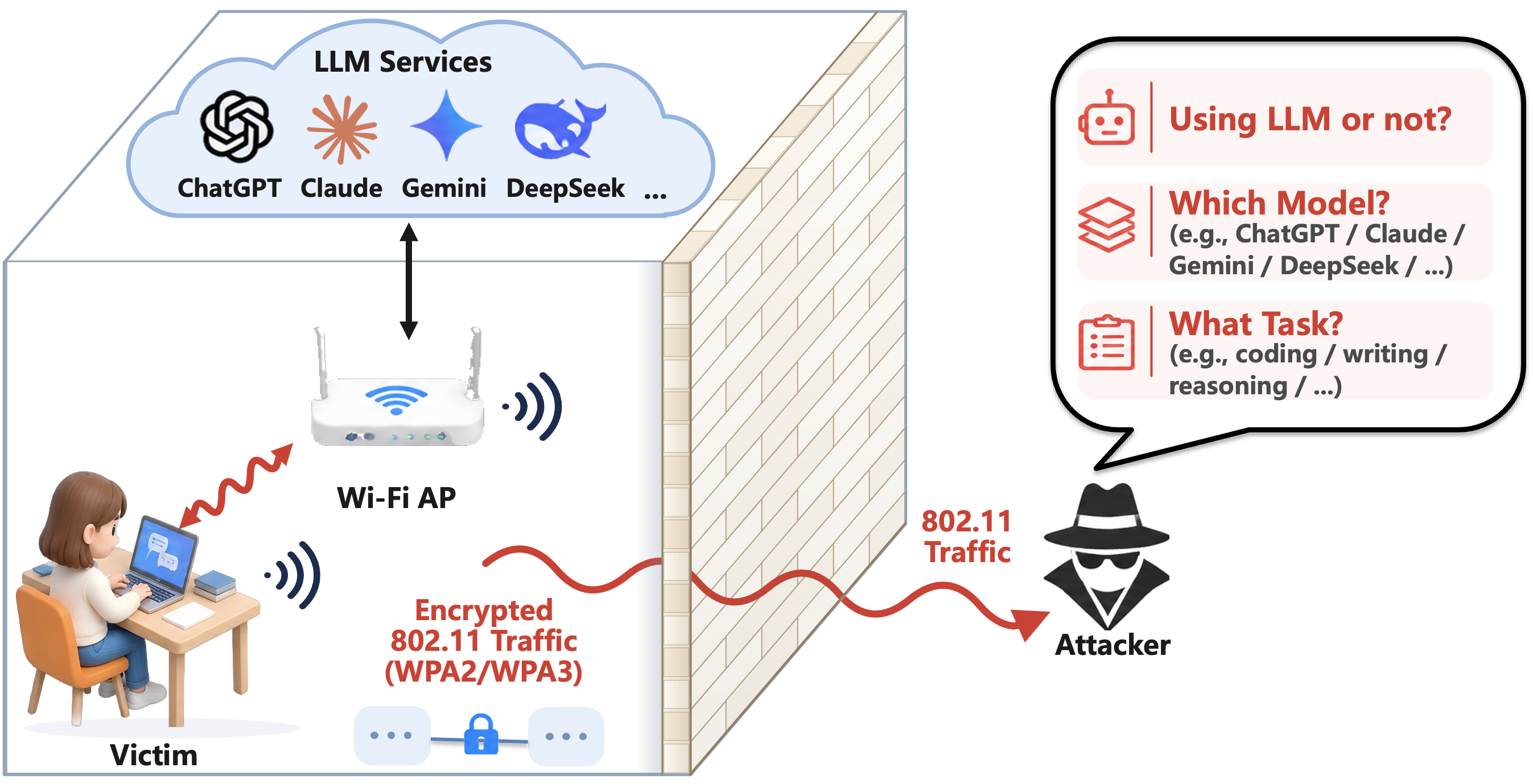}
    \caption{A nearby observer passively captures encrypted 802.11 frames exchanged between the user's device and the Wi-Fi access point.}
    \label{fig:threat_model}
\end{figure}

\section{Threat Model}
\label{sec:threat}

\begin{figure*}[t]
    \centering
    \includegraphics[width=\textwidth]{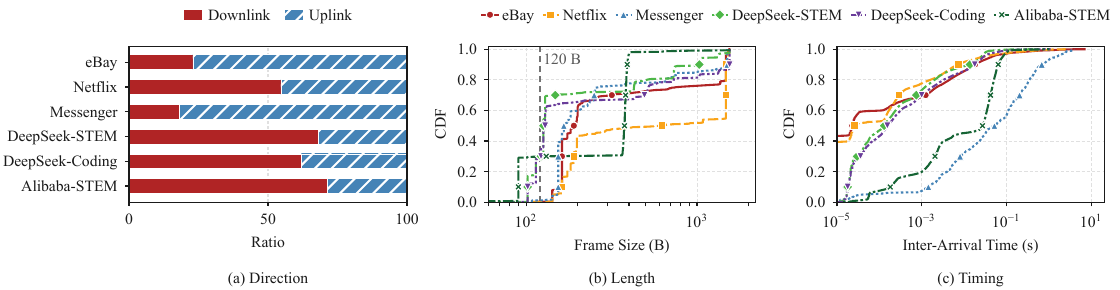}
    \caption{Feasibility study. Uplink and downlink frame shares and distributions of frame sizes and inter-arrival times for ordinary apps and LLM tasks.}
    \label{fig:feasibility}
\end{figure*}

\mypara{Attacker's Goals and Motivations}
We consider a typical indoor Wi-Fi environment, such as a home or office, where a Wi-Fi access point provides Internet connectivity, as illustrated in Fig.~\ref{fig:threat_model}.
We focus on LLM services hosted in the cloud.
We refer to the user's device as the target device.
A nearby observer, such as a colleague or neighbor, seeks to monitor the user's LLM activities without accessing the device or joining the network.
During an observation interval, the adversary records the frames exchanged between the target device and its AP, together with each frame's direction, length, and capture timestamp.
The adversary aims to infer, solely from this record, whether the target user is interacting with an LLM service, which model deployment is being used, and what task category the user is performing.
Here, a model deployment denotes a particular model served by a particular provider.
An observer outside the protected network may thus learn which LLM service the user accesses and whether they use it for a task such as coding, even while prompts and responses remain encrypted.

\mypara{Attacker's Capabilities and Knowledge}
We consider an adversary within radio range of the AP who passively captures encrypted IEEE 802.11 data frames exchanged between the target device and the AP using a monitor-mode receiver.
The adversary can read exposed MAC header fields, including device addresses, and record these measurements without joining the Wi-Fi network or obtaining its credentials or session keys.
WPA2 or WPA3 encrypts the frame bodies that carry IP and transport headers and application data~\cite{yang2024macprint,wang2025offpath}.
The adversary neither decrypts nor injects, modifies, or disrupts network traffic.
To train the inference models, the adversary can use its own devices and accounts to collect labeled Wi-Fi traffic from ordinary apps and known tasks on the candidate LLM deployments.

\mypara{Assumptions and Scope}
We assume that the adversary can monitor the channel carrying the target traffic and identify the MAC addresses that are active on it,
without knowing in advance which address belongs to the target device or user, since the task is LLM-usage recognition rather than user identification.
Frames from different apps on one device carry the same MAC address,
and randomized addresses change at most once a day~\cite{martin2017mac}, so an address remains stable within a session.
Where identity is required, the behavioral profiling of U-Print~\cite{huang2025uprint} can link an observed address to a user.
The receiver may miss some frames, and the adversary runs inference without the user's activity logs or the exact start and end times of each prompt.
The adversary can recognize only deployments and task categories covered by the labeled training captures.
The task recognizer assigns a task category and does not attempt to recover exact prompts or responses.
Continuous tracking while the user runs arbitrary combinations of apps at the same time is outside the evaluation scope.

\section{The Side Channel of Wi-Fi MAC Frames}
\label{sec:sidechannel}

\subsection{LLM signatures in 802.11 frames}
\label{sec:sc_theory}

Here, we examine which LLM signatures remain observable in 802.11 frames and assess their practicality on actual Wi-Fi traffic. For the $j$-th frame, a passive observer measures the arrival time $t_j$, the direction $d_j\in\{-1,+1\}$ inferred from the transmitter and receiver MAC addresses ($+1$ for downlink frames and $-1$ for uplink frames), and the length $\ell_j$, so the observed sequence is
\begin{equation}
\mathcal{O}=\{(d_j,\ell_j,t_j)\}_{j=1}^{n_{\mathrm{obs}}},
\label{eq:observation}
\end{equation}
where $n_{\mathrm{obs}}$ is the number of captured frames. The direction and the length remain visible under WPA2/WPA3 and are measured directly from the captured frame~\cite{ieee80211}.
The application-level information is conveyed by two derived sequences: the sequence of lengths and the sequence of inter-arrival times.

\mypara{Response Chunking in Frame Length}
An LLM response arrives at the client as a sequence of chunks, with each chunk transmitted in one or more transport segments.
Let $\alpha$ denote the mean number of bytes per token and $r_c$ the number of tokens grouped by the service into a single chunk. A chunk therefore contains $\alpha r_c$ bytes, and, with $h$ representing the MAC header and frame check sequence, a plain MAC protocol data unit (MPDU) has length $\min(\alpha r_c+h,L_{\max})$.

A frame, however, is not generated independently. In 802.11n/ac, the AP combines multiple MPDUs destined for the same station into a single transmission, while each MPDU within the aggregate retains its own header and length~\cite{ieee80211n}. Consequently, a monitor-mode receiver observes one length per frame. An aggregated MAC service data unit (A-MSDU) is the exception: a single MPDU may contain several upper-layer packets. Because the AP populates subframes using whatever data is queued for the station, a frame may contain the chunk along with $m$ additional subframes carrying additional chunks from the same response when the station is running only this application, or packets from other applications otherwise. Its length is
\begin{equation}
\ell=\min\left(\alpha r_c+\sum_{j=1}^{m}\left(s_j+h_s\right)+h,\ L_{\max}\right),
\label{eq:length_law}
\end{equation}
where $h_s$ denotes the A-MSDU subframe header, \(s_j\) denotes the payload length of the \(j\)-th additional A-MSDU subframe, and $L_{\max}$ denotes the maximum MPDU length.
When $m=0$, Eq.~\eqref{eq:length_law} becomes $\min(\alpha r_c+h,L_{\max})$, making the length a fingerprint of the chunking policy: a service that places only a small number of tokens in each chunk produces many small frames, whereas one that places more tokens produces fewer, larger frames.
When $m>0$, the chunk occupies a frame with other subframes, and the policy remains observable only through the monotonic dependence of $\ell$ on chunk size.
Eq.~\eqref{eq:length_law} is a simplified approximation rather than an exact chunk-to-frame mapping: it disregards Transmission Control Protocol segmentation, TLS-to-segment correspondence, chunk merging, and the specifics of MAC aggregation, capturing only how the chunking policy alters the length distribution.

\mypara{Response Pacing in Frame Time}
The gap between two captured frames depends on when each frame becomes ready to send and how long it takes to reach the observer.
Consider two consecutive transmissions captured at $t_{j-1}$ and $t_j$.
Let $S_j$ be the difference between the times when frames $j$ and $j-1$ become ready at their Wi-Fi transmitters.
Let $Q_j$ be the delay from when frame $j$ becomes ready until capture, including time spent in the transmit queue.
The gap is
\begin{equation}
\Delta_j=t_j-t_{j-1}=S_j+\left(Q_j-Q_{j-1}\right).
\label{eq:timing_law}
\end{equation}
When two downlink frames carry successive parts of the same response, $S_j$ can reflect the service's sending interval $X_j$.
A gap from an uplink request to the first downlink frame of its response can also include response latency.
The observer can infer each frame's direction from its header.
Encryption hides the contents needed to match frames directly to requests and responses.
For downlink pairs from the same response, the mean observed gap equals the mean of $S_j$ if both frames experience the same mean delay.
If the queue builds up and the later frame waits longer on average, that extra delay widens the mean observed gap.
A monitor-mode receiver may fail to capture some frames.
We represent each missed frame as independent thinning with probability $p$ and define $q=1-p$.
Let $\Delta_{\mathrm{obs}}$ be the inter-arrival time actually measured by the observer, the interval between two successive captured frames rather than between two successive transmitted frames.
It is a random sum of $G$ original intervals, where $G$ follows a geometric distribution on $\{1,2,\dots\}$ with $\Pr(G=k)=q\,p^{k-1}$~\cite{ross2014}, yielding $\mathbb{E}[\Delta_{\mathrm{obs}}]=\mathbb{E}[\Delta_j]/{q}$, where $\Delta_j$ is a transmitted inter-frame interval. Thus, the measured mean interval equals the true mean divided by the capture probability, meaning that loss systematically enlarges the timing channel by $1/q$. Unknown loss may therefore be mistaken for deployment variation.

\begin{figure*}[t]
    \centering
    \includegraphics[width=0.95\textwidth]{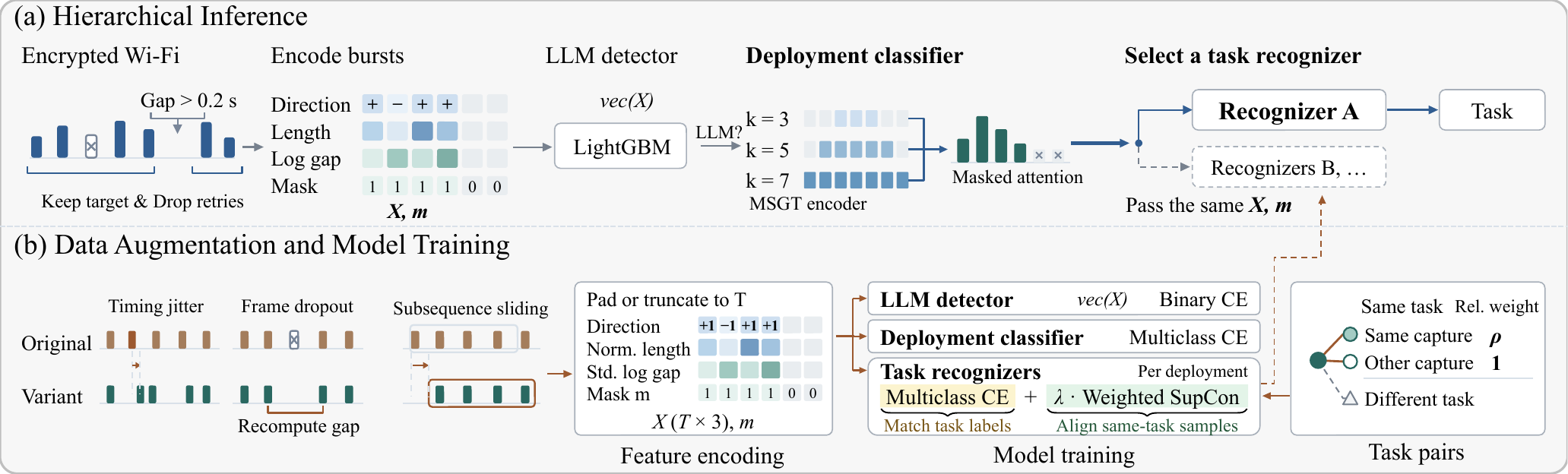}
    \caption{System architecture of TokenSniffer. (a) presents the inference pipeline, where the LLM detector identifies candidate LLM traffic, and the deployment classifier routes each sample to the corresponding deployment-specific task recognizer to infer LLM usage, model deployment, and task category. (b) illustrates the data augmentation and model training process, including traffic sample augmentation and weighted supervised contrastive learning.}
    \label{fig:system_architecture}
\end{figure*}

\subsection{Experimental Validation}
\label{sec:feasibility}

The two signatures introduced in Section~\ref{sec:sc_theory} yield testable predictions: a service's chunking policy determines its frame lengths according to Eq.~\eqref{eq:length_law}, its transmission pacing determines inter-arrival times according to Eq.~\eqref{eq:timing_law}, and these mechanisms operate at distinct granularities.
We evaluate these predictions using observed traffic.
A HUAWEI HNL-WXX9 laptop is used to sniff the wireless traffic exchanged between a DELL Precision-7780 laptop and a TP-Link WDR5620 Wi-Fi router.
We gather six traffic groups: three are generated by conventional applications, namely eBay, Netflix, and Messenger, while the remaining three correspond to LLM usage scenarios, consisting of DeepSeek's DeepSeek-V4-Flash for STEM knowledge and coding tasks, and Alibaba's DeepSeek-V4-Flash for the STEM knowledge task.
Each traffic group lasts approximately three minutes.
Fig.~\ref{fig:feasibility} shows the downlink-to-uplink frame ratios together with the empirical cumulative distribution functions (CDFs) of frame sizes and frame inter-arrival times.

\textbf{(i) Direction.}
The variable $d_i$ in Eq.~\eqref{eq:observation} distinguishes the two traffic categories, as illustrated in Fig.~\ref{fig:feasibility}~(a).
The three LLM activities send $68.1\%$, $62.0\%$, and $71.3\%$ of their frames in the downlink direction, whereas the corresponding percentages for Messenger, eBay, and Netflix are $18.3\%$, $23.0\%$, and $54.7\%$, respectively.
Conventional applications that retrieve a document once typically generate a small number of large uplink requests followed by bulk downlink transmission, whereas an LLM exchange maintains communication in both directions.

\textbf{(ii) Frame Length.}
The chunking behavior predicted by Eq.~\eqref{eq:length_law} is reflected in a concentration of small frames: below $120$~B, the LLM activities contain $28.3$--$29.9\%$ of their frames, while the conventional applications contain no more than $1.1\%$, as shown in Fig.~\ref{fig:feasibility}~(b).
This corresponds to the $m=0$ regime of Eq.~\eqref{eq:length_law}, where each frame contains one chunk and its length is governed by $\alpha r_c+h$: token-level streaming produces numerous small frames, whereas bulk content transfer produces fewer, larger frames.

\textbf{(iii) Sending Pacing.}
Eq.~\eqref{eq:timing_law} indicates that two deployments of the same model may pace their responses differently even when performing the same task, with the distinction manifested in inter-arrival times rather than frame lengths.
For the STEM knowledge task, the median frame size increases only from $126$~B for DeepSeek's service to $376$~B for Alibaba's, a factor of $3.0$, whereas the median inter-arrival time increases from $0.13$~ms to $27.0$~ms, a factor of $208$, as shown in Fig.~\ref{fig:feasibility}~(b) and (c).
Thus, the two deployments differ substantially more in when they transmit than in how much they transmit in each frame, precisely matching the asymmetry that Eq.~\eqref{eq:timing_law} assigns to the pacing term $\mathbb{E}[X_i]$.

\textbf{(iv) Task Effects.}
Because the mean spacing is determined by the deployment rather than by the task, task-specific differences are expected to be secondary, and the measurements confirm this: for DeepSeek's DeepSeek-V4-Flash, the STEM knowledge and coding tasks differ by only $3$~B in median frame size and by $0.025$~ms in median inter-arrival time, with the most evident distinction occurring in the fraction of exceptionally short gaps, namely $48\%$ below $0.1$~ms for STEM knowledge compared with $43\%$ for Coding.

Observations (i)--(iv) demonstrate that both signatures from Section~\ref{sec:sc_theory} remain observable despite link-layer encryption and are distinguished by granularity.
They also establish the order in which the two should be resolved: the deployment determines the pacing, on top of which a task-level difference is superimposed.
Based on these findings, we develop \method{} to learn such patterns and leverage this hierarchy during inference.

\section{System Design}
\label{sec:method}

\subsection{System Overview}
\label{sec:system_overview}

\method{} is a novel passive system that infers LLM usage, model deployment, and task category from encrypted Wi-Fi MAC frames.
As depicted in Fig.~\ref{fig:system_architecture}, \method{} runs on a computer equipped with a wireless network card and can be deployed around targeted areas to sniff 802.11 traffic over the air.
Specifically, a monitor-mode receiver within radio range of the access point captures the encrypted frames that the target device exchanges with its access point.
\method{} undergoes two phases.
In the offline phase, the detector, the deployment classifier, and the task recognizers are trained on labeled wireless traffic collected in advance.
In the inference phase, \method{} predicts the LLM usage, the model deployment, and the task category of newly captured frames without any label.
Since the observer only listens and never decrypts protected frame bodies or transmits, the attack is passive and does not generate network-visible traffic or disrupt the target device's communications. As shown in Fig.~\ref{fig:system_architecture}, \method{} consists of two core components: hierarchical inference and data augmentation and model training.
\begin{itemize}[leftmargin=*]
\item \textbf{Hierarchical Inference.}
First, this component segments raw wireless traffic into bursts, uses the burst structure to locate where each session sample starts, and normalizes the sample to a fixed length. Then, it resolves the three inference targets from coarse to fine through a hierarchical architecture: an LLM detector identifies candidate LLM traffic, a deployment classifier predicts the model deployment, and its prediction selects a deployment-specific task recognizer that predicts one of candidate task categories.
\item \textbf{Data Augmentation and Model Training.} This component augments training samples through timing jitter, frame dropout, and subsequence sliding. It then trains deployment-specific task recognizers on original and augmented samples using joint cross-entropy and weighted supervised contrastive losses to improve task discrimination and robustness to observation variations.
\end{itemize}

\subsection{Hierarchical Inference}
\label{sec:hierarchical_inference}
\mypara{Traffic Preprocessing}
The first step of \method{} is to convert raw wireless traffic into bursts and then into fixed-length feature samples. We retain only 802.11 data frames associated with the target device, remove retransmitted frames, and order the remaining frames by capture time.
We segment the retained frame sequence into bursts using an inter-frame gap threshold of $0.2$~s.
Whenever this threshold is exceeded, the later frame starts a new burst.
A burst is retained if it contains at least two frames and spans at least $0.5$~s.
The same preprocessing procedure is applied to non-LLM and LLM traffic. Each recorded session yields exactly one sample and the burst is used only to locate where the sample starts.
Bursts differ widely in duration and frame count, because a user may interact with an application for a few seconds or for minutes.

We therefore represent every sample at a fixed number of frame positions, which gives the system a uniform input.
For this reason, each sample is truncated or right-padded to $T$ frame positions, where $T$ denotes the fixed number of positions.
For a sample containing $n$ retained frames, we keep the first $N=\min(n,T)$ frames and fill the remaining positions with padding entries.
We construct a validity mask $\mathbf{m}\in\{0,1\}^{T}$, where $\mathbf{m}_j=1$ for $j\leq N$ and $\mathbf{m}_j=0$ otherwise.
Features are computed only at valid positions of a sample. For each valid position $j\in\{1,\ldots,N\}$, let $d_j\in\{-1,+1\}$ denote the frame direction, with $+1$ for downlink frames and $-1$ for uplink frames.
Let $\ell_j>0$ denote the frame length.
The first input channel encodes direction $x_j^{(1)}=d_j$.
The second input channel encodes normalized frame length:
\begin{equation}
x_j^{(2)}
=
\min\left(
\frac{\ell_j}{\ell_{0.999}},1
\right),
\label{eq:length_representation}
\end{equation}
where $\ell_{0.999}$ is the 99.9th percentile of lengths of retained frames in the training set.
This high percentile provides a reference scale for the observed frame lengths, while clipping limits the influence of unusually large values.
Let $t_j$ denote the capture timestamp of valid frame position $j$.
We set $\Delta_1=0$ and define $\Delta_j=t_j-t_{j-1}$ for $j=2,\ldots,N$, as in Eq.~\eqref{eq:timing_law}.
The third channel is the standardized log inter-frame arrival time:
\begin{equation}
x_j^{(3)}
=
\frac{
\log(1+\Delta_j/\tau_0)-\mu_t
}{
\sigma_t
},
\label{eq:timing_representation}
\end{equation}
where $\tau_0=1$~ms, and $\mu_t$ and $\sigma_t$ are the mean and standard deviation of the log-transformed inter-frame arrival times at valid training positions.
The log transform compresses the dynamic range of inter-frame intervals, while standardization provides a consistent input scale.

For each sample, the resulting input is $\mathbf{X}\in\mathbb{R}^{T\times 3}$, with $\mathbf{X}_{j,:}=(x_j^{(1)},x_j^{(2)},x_j^{(3)})$ at valid positions.
All three channels are set to zero at padding positions, which are excluded from feature normalization and attention pooling. Based on the constructed feature sample, the next step of \method{} is to infer LLM activities.
A key challenge in task inference is that traffic patterns depend not only on the underlying task but also on the model deployment.
Consequently, samples from the same task may exhibit substantially different temporal characteristics across deployments, while samples from different tasks may share similar traffic patterns.
Training a single task recognizer on all deployments may therefore introduce substantial intra-class variation and complicate the learning of task-discriminative features.
This motivates our hierarchical inference design, where deployment classification precedes task recognition. Hence, we implement the LLM inference task as a cascade of three stages.
The coarsest inference is whether wireless traffic belongs to an LLM interaction at all.
Once an interaction is known to be LLM traffic, the next level is which model deployment serves it, which narrows the range of possible traffic patterns.
The finest level is which task category the interaction belongs to.
In this way, we construct an LLM detector, a deployment classifier, and multiple task recognizers.
Specifically, an LLM detector $f_{\mathrm{llm}}$ predicts $\hat{y}_{\mathrm{llm}}\in\{0,1\}$, where 1 denotes LLM traffic.
For samples classified as LLM traffic, a deployment classifier $f_{\mathrm{dep}}$ predicts $\hat{y}_{\mathrm{dep}}\in\{1,\ldots,M\}$, where $M$ is the number of model deployments.
Its prediction selects the corresponding task recognizer $f_{\mathrm{task}}^{(\hat{y}_{\mathrm{dep}})}$, which predicts one of $K$ task categories.
The inference procedure is
\begin{equation}
\begin{aligned}
\hat{y}_{\mathrm{llm}} &= f_{\mathrm{llm}}(\operatorname{vec}(\mathbf{X})), \\
\hat{y}_{\mathrm{dep}} &= f_{\mathrm{dep}}(\mathbf{X},\mathbf{m}),
&& \text{if }\hat{y}_{\mathrm{llm}}=1, \\
\hat{y}_{\mathrm{task}} &= f_{\mathrm{task}}^{(\hat{y}_{\mathrm{dep}})}
(\mathbf{X},\mathbf{m}),
&& \text{if }\hat{y}_{\mathrm{llm}}=1.
\end{aligned}
\label{eq:hierarchical_inference}
\end{equation}
Here $\operatorname{vec}(\cdot)$ denotes the vectorization operator, which flattens the $T\times3$ representation into a single vector, so that $\operatorname{vec}(\mathbf{X})\in\mathbb{R}^{3T}$. We next introduce the three core components: the detector, classifier, and recognizers.

\mypara{LLM Detector}
The LLM detector uses LightGBM~\cite{ke2017lightgbm} for binary classification and receives $\operatorname{vec}(\mathbf{X})$. Vectorization preserves the three input feature types without introducing additional identifiers or traffic features. At this coarse level, aggregate rate and timing statistics over the sample are sufficient. We choose LightGBM for its fast training and histogram-based tolerance of heterogeneous feature scales. The detector uses 500 boosting rounds, a learning rate of 0.03, at most 31 leaves per tree, and at least 50 samples per leaf, with no explicit maximum tree depth. Samples classified as LLM traffic proceed to the deployment classifier.

\mypara{Deployment Classifier}
The deployment classifier uses a temporal encoder and classification head to predict the model deployment from $\mathbf{X}$ and $\mathbf{m}$.
Deployments remain distinct classes even when sharing the same underlying model.
Since deployment determines response streaming behavior, the same task may exhibit different rate and timing patterns across deployments.
The predicted class guides task recognition by indicating the expected patterns, without requiring readable application-service identifiers.

To capture traffic patterns that unfold over different temporal spans of a frame sequence, we employ a multi-scale gated temporal (MSGT) encoder, followed by masked attention pooling to obtain a fixed-dimensional sample embedding. The different scales capture complementary aspects of an LLM interaction: short-term patterns reflect bursts and inter-frame gaps, whereas longer-term patterns capture sustained responses and phase-wise traffic changes within an interaction window. Each scale branch takes the complete input representation and projects it to a shared channel width \(d\). The branches operate in parallel with different kernel sizes, while stacked dilated residual blocks further expand their receptive fields~\cite{bai2018tcn}. All convolutions are non-causal and use symmetric padding to preserve the sequence length. Within each block, a dilated convolution generates two feature tensors, \(\mathbf{U}\) and \(\mathbf{V}\), with \(\mathbf{V}\) representing the gate logits. The gated features are computed as \(\mathbf{Q}=\tanh(\mathbf{U})\odot \text{Sigmoid}(\mathbf{V})\), where \(\odot\) denotes elementwise multiplication. This gating mechanism modulates the filtered features at each temporal position and channel~\cite{oord2016wavenet}. After dropout, a pointwise convolution maps \(\mathbf{Q}\) to a residual update, which is added to the block input before layer normalization.

The branch outputs are concatenated along the channel dimension and fused by a pointwise convolution, followed by a Gaussian error linear unit~\cite{hendrycks2016gelu} and dropout.
The fused sequence retains $D$ channels.
Masked attention pooling then aggregates the valid positions into a sample embedding~\cite{ilse2018attention}.
A two-layer scoring network with a tanh activation assigns a scalar score to each position.
Softmax normalization over valid positions provides the weights for a weighted sum of the fused features.
Padding positions receive zero weight.
Let $F_\theta$ denote the encoder together with masked attention pooling.
For the $i$-th training sample, which may be the original or an augmented copy, the sample embedding $\mathbf{h}_i\in\mathbb{R}^{D}$ and the task probabilities are
\begin{equation}
\begin{aligned}
\mathbf{h}_i &= F_\theta(\mathbf{X}_i,\mathbf{m}_i),\quad
\pi_i &=
\operatorname{Softmax}\bigl(g_\phi(\mathbf{h}_i)\bigr),
\end{aligned}
\label{eq:task_representations}
\end{equation}
where $g_\phi$ is a multilayer perceptron (MLP) layer producing $K$ logits.
In our implementation, the encoder uses a channel width of $D=192$ and three parallel branches with kernel sizes of 3, 5, and 7, each containing four temporal convolutional levels.
The dropout rate is 0.3, and the attention-pooling network has a hidden width of 64.
The classification head of the deployment classifier contains one hidden layer with 128 units followed by an output layer with nine logits, one per deployment.

\mypara{Task Recognizer}
The task recognizers share the same temporal encoder architecture as the deployment classifier, with classification heads for their respective prediction targets. They are trained separately and do not share parameters. Each deployment-specific task recognizer receives $\mathbf{X}$ and $\mathbf{m}$ and predicts one of $K$ task categories. Its classification head contains a 128-unit hidden layer followed by an output layer with $K=8$ logits. It is trained using labeled samples from its own deployment, allowing it to model task-related traffic patterns within that deployment.

\subsection{Data Augmentation and Model Training}
\label{sec:task_training}

\mypara{Traffic Sample Augmentation}
To the best of our knowledge, no publicly available dataset captures LLM traffic at the MAC layer. Moreover, collecting a large-scale dataset for model training would be prohibitively time-consuming and labor-intensive, as it requires repeated wireless captures under controlled deployment conditions with corresponding task labels. To address this challenge, we propose three wireless traffic augmentation methods tailored to the characteristics of wireless transmission to diversify training samples from limited labeled captures.

Our augmentation methods are motivated by three observations:
1) Wireless contention and transmission scheduling introduce variability in the arrival times of captured frames.
2) A passive receiver may fail to capture some wireless frames in practice, resulting in incomplete traffic traces and altered inter-frame intervals among the retained frames.
3) Different observation-window alignments may expose different portions of the same interaction. We design one augmentation method for each of these observations.

\textit{1) Timing Jitter.}
The arrival times recorded at a passive receiver are subject to small fluctuations due to wireless contention and transmission scheduling.
To reduce sensitivity to such fluctuations, we add zero-mean Gaussian noise to the log-transformed inter-frame intervals $\log(1+\Delta_j/\tau_0)$, with a noise standard deviation of $0.05\sigma_t$, where $\sigma_t$ is estimated from the training data.
The perturbed values are converted back to nonnegative inter-frame intervals, with the first interval set to zero.
Frame order, direction, and length remain unchanged.

\textit{2) Frame Dropout.}
Due to the openness of the wireless medium, wireless frames are frequently missed during wireless capture.
To introduce variation in capture completeness, we sample a drop probability $p$ once per sample from $\mathcal{N}(\mu_p,\sigma_p^2)$ truncated to $[0,p_{\max}]$, where $0<p_{\max}<1$.
We retain the first valid position and independently remove the remaining valid positions with probability $p$.
Inter-frame arrival times are recomputed from the timestamps of the retained frames.
This transformation approximates missing observations at the passive receiver while preserving the order, directions, and lengths of retained frames.

\textit{3) Subsequence Sliding.}
The exact alignment of the observation window with a burst onset is not known, and a model trained at a single alignment may not generalize to the others.
To reduce the model's dependence on exact alignment with a detected burst onset, we vary the observation window for bursts.
For the $n$ retained frames of a burst, we uniformly sample a starting offset $o\in\{0,\ldots,\lfloor(n-1)/4\rfloor\}$, which keeps most of the original burst within the window, and retain the next $\min(T,n-o)$ consecutive frames.
The resulting sequence is right-padded to length $T$ when necessary.
Timing is re-anchored at the first retained frame.
The transformation preserves frame order and keeps the selected window within the source sample's boundary.

We apply each transformation independently to every training sample, generating three augmented samples per original sample. Both the augmented samples and the original samples are used for training. Each augmented sample retains the class label and capture identifier of its source sample. No augmentation is applied to validation or test samples.

\mypara{Weighted Contrastive Learning}
Because we adopt a hierarchical inference architecture, the training data of each task recognizer are significantly smaller than those of the LLM detector and the deployment classifier.
The detector and the classifier each observe samples from all deployments, whereas a task recognizer is trained only on the samples of the deployment assigned to it.
We therefore train the detector and the classifier directly with the cross-entropy loss, and complement the cross-entropy loss of a task recognizer with supervised contrastive learning (SupCon), which encourages alignment among same-task representations and separation between different-task representations~\cite{khosla2020supervised}.
This additional objective compensates for the limited training data of a task recognizer by constraining the representation space, on which cross-entropy alone imposes no explicit constraint.

The contrastive objective operates on a normalized embedding produced by the MLP layer $g_\psi$ applied to the sample embedding.
The projection MLP $g_\psi$ has two layers with widths of 128 and 64.
For the $i$-th training sample, the normalized contrastive embedding is defined as
\begin{equation}
\mathbf{z}_i=\frac{g_\psi(\mathbf{h}_i)}{\|g_\psi(\mathbf{h}_i)\|_2}.
\label{eq:contrastive_embedding}
\end{equation}
In our setting, task-label supervision alone does not specify how the different kinds of positive pairs should be treated, because standard SupCon averages all positives uniformly.
We therefore distinguish two positive relationships that serve different purposes.
Same-capture positives, formed by the original and augmented samples of one capture, enforce consistency under the observation perturbations introduced by augmentation, whereas cross-capture positives, formed by samples from distinct captures that share the same task label, encourage alignment across separate interactions.
To control the relative emphasis on these relationships, we distinguish same-capture and cross-capture positives and introduce a per-positive loss-weight ratio.
Let $\mathcal{I}$ index the samples in a minibatch.
The $i$-th sample has a task label $y_i$, a capture identifier $c_i$, and a normalized embedding $\mathbf{z}_i$.
Define $A(i)=\mathcal{I}\setminus\{i\}$ as the index set of the other samples in the minibatch and the positive set as $P(i)=\{u\in A(i):y_{u}=y_i\}$.
For a positive $u\in P(i)$, the contrastive term is
\begin{equation}
\mathcal{L}_{i,u}
=
-\log
\frac{
\exp(\mathbf{z}_i^\top \mathbf{z}_{u}/\tau_c)
}{
\sum_{a\in A(i)}
\exp(\mathbf{z}_i^\top \mathbf{z}_a/\tau_c)
},
\label{eq:positive_contrastive_term}
\end{equation}
where $\tau_c>0$ is the contrastive temperature.
The denominator includes all other samples, including both positives and negatives.
For a sample with at least one positive, standard SupCon assigns equal loss weights to all positives:
\begin{equation}
\mathcal{L}_{\mathrm{SupCon},i}
=
\frac{1}{|P(i)|}
\sum_{u\in P(i)}\mathcal{L}_{i,u}.
\label{eq:standard_supcon}
\end{equation}
To distinguish capture relationships, we partition $P(i)$ into two disjoint strata:
\begin{equation}
\begin{aligned}
P_s(i)
&=
\{u\in A(i):y_{u}=y_i,\ c_u=c_i\}, \\
P_c(i)
&=
\{u\in A(i):y_{u}=y_i,\ c_u\ne c_i\}.
\end{aligned}
\label{eq:positive_strata}
\end{equation}
Here, $P_s(i)$ contains same-capture positives and $P_c(i)$ contains cross-capture positives.
A capture identifier denotes one original recorded interaction.
Repeated recordings of the same prompt therefore have different capture identifiers.

We define $\rho>0$ as the loss-weight ratio of an individual same-capture positive to an individual cross-capture positive.
Each same-capture positive receives $\rho$ times the loss weight of each cross-capture positive, while the positive weights for each sample sum to one.
The resulting weighted stratified supervised contrastive loss is
\begin{equation}
\mathcal{L}_{\mathrm{WS}}
=
\frac{1}{|\mathcal{I}_{+}|}
\sum_{i\in\mathcal{I}_{+}}
\frac{
\rho\sum_{u\in P_s(i)}\mathcal{L}_{i,u}
+
\sum_{u\in P_c(i)}\mathcal{L}_{i,u}
}{
\rho |P_s(i)|+|P_c(i)|
},
\label{eq:weighted_supcon}
\end{equation}
where $\mathcal{I}_{+}=\{i\in\mathcal{I}:|P(i)|>0\}$ denotes samples with at least one positive.
Empty strata contribute zero to the numerator.
With a single available stratum, the loss reduces to its uniform average.
Samples without positives are excluded from the contrastive average.
Setting $\rho=1$ recovers standard SupCon under the same averaging convention.

To combine task-label supervision with contrastive representation learning, each deployment-specific task recognizer is trained with the joint objective
\begin{equation}
\mathcal{L}
=
\mathcal{L}_{\mathrm{CE}}
+
\lambda\mathcal{L}_{\mathrm{WS}},
\label{eq:joint_objective}
\end{equation}
where $\mathcal{L}_{\mathrm{CE}}$ is the cross-entropy loss computed from the predicted task probabilities $\pi_i$ and task labels $y_i$, and $\lambda\geq 0$ controls the contribution of the contrastive objective.
The cross-entropy term directly supervises task prediction, while $\mathcal{L}_{\mathrm{WS}}$ promotes consistency across samples of the same capture and alignment across distinct same-task captures.

\section{Evaluation}
\label{sec:evaluation}

\subsection{Evaluation Methodology}
\label{sec:evaluation_methodology}

\begin{figure}[t]
    \centering
    \includegraphics[width=\columnwidth]{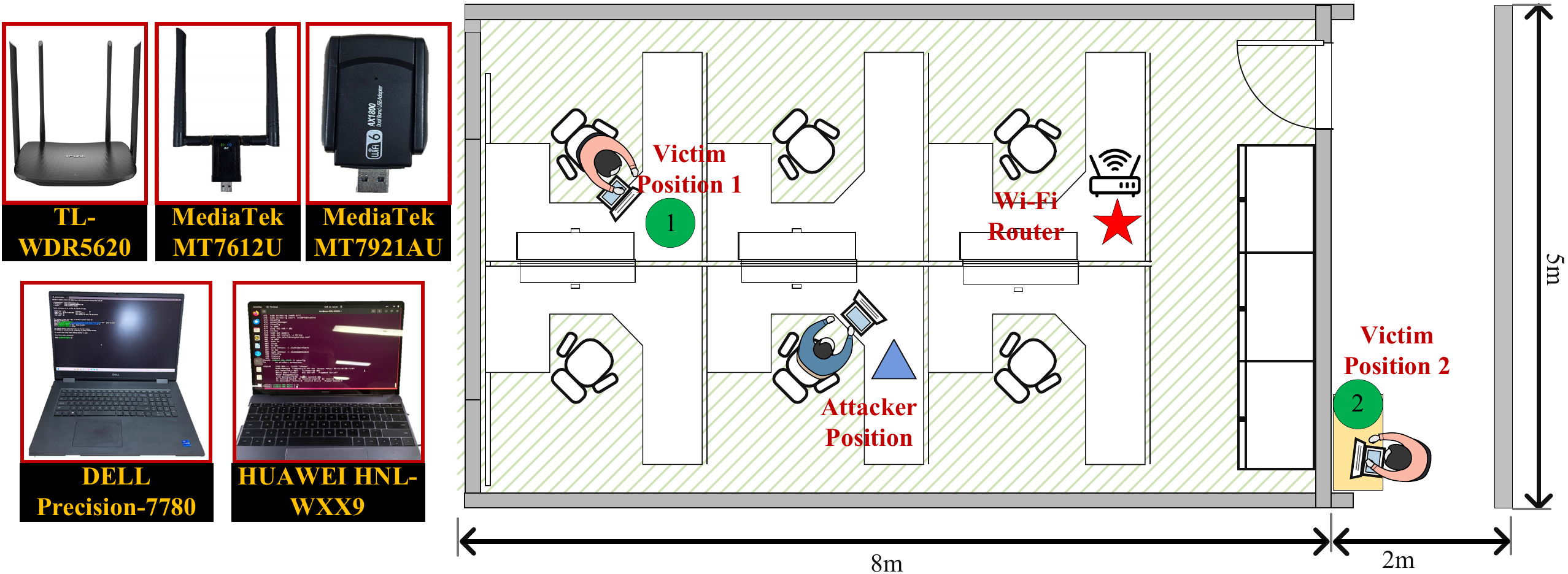}
    \caption{Experimental Setup.}
    \label{experimental_setup}
\end{figure}

\mypara{\textbf{Implementation}}
We implement \method{} on a DELL Precision-7780 laptop, a HUAWEI HNL-WXX9 laptop, and a TP-Link WDR5620 Wi-Fi router, as illustrated in Fig.~\ref{experimental_setup}.
The DELL laptop serves as the target device and runs on an Intel Core i7-13850HX processor with 64 GB of RAM. The HUAWEI laptop functions as the attacker device, running Kali-2026.2 and featuring an AMD Ryzen 7 4800H processor, 16 GB of RAM, and an AMD Radeon GPU.
For communication with the Wi-Fi router over the 2.4-GHz band, the target device uses one of two USB wireless network interface cards (NICs), namely, the MediaTek MT7612U and the MediaTek MT7921AU.
The attacker device uses a MediaTek MT7921AU NIC configured in monitor mode via Airmon-ng to capture MAC-layer traffic exchanged between the Wi-Fi router and the target device using Airodump-ng.

\mypara{\textbf{Data Collection and Datasets}}
As illustrated in Fig.~\ref{experimental_setup}, the target device is placed at two locations sequentially to produce distinct LLM and ordinary-app traffic.
Location 1 is in the same room as the attacker, while Location 2 is situated in a corridor adjacent to the room.
The training and validation datasets are collected with the target device using the MT7612U NIC at Location 1, whereas the testing dataset is collected with the target device using the MT7921AU NIC at Location 2.
The testing dataset therefore introduces both a location shift and a wireless-NIC change relative to the training and validation datasets.

We generate LLM traffic on the target laptop using nine model deployments.
We treat DeepSeek- and Alibaba-hosted DeepSeek-V4-Flash as separate deployments.
Prompts are sampled from LMSYS-Chat-1M~\cite{zheng2024lmsys} and annotated according to the eight MT-Bench task categories~\cite{zheng2023judging}, with temperature set to 1.0, thinking mode disabled, and response streaming enabled.
Each category initially contains 500 prompts.
Prompts triggering model safety policies are consistently removed across deployments, leaving 3,938 unique prompts.
Two annotators manually assigned each prompt exactly one of the eight categories, basing their choice on the requested operation rather than the topic and, for requests involving multiple subtasks, on the primary expected output.
The annotators subsequently compared their labels, and prompts for which they disagreed were excluded.
We randomly split the prompts into three disjoint subsets at an 8:1:1 ratio.
The 80\% training and 10\% validation subsets are collected at Location 1, while the remaining 10\% are used for testing at Location 2, preventing prompt overlap.
Each retained prompt is sequentially submitted twice to each deployment, yielding 70,884 LLM sessions.
After preprocessing, each session yields exactly one sample.
Bursts are used only to locate the sample start, and bursts shorter than 0.5\,s are not used as anchors.
At each location, we also run 25 ordinary apps on the target device.
The collected LLM and ordinary apps are listed in Table~\ref{tab:dataset-b-configs}.
We extract feature samples from raw wireless traffic using the preprocessing method in Subsection~\ref{sec:hierarchical_inference}.
Ground-truth labels are derived from synchronized activity logs and prompt-level annotations.
The training, validation, and testing datasets comprise 56,707/1,586, 7,088/198, and 7,089/198 LLM/ordinary-app samples, respectively. The 70,884 collected LLM sessions thus yield 70,884 samples, of which 56,707 are used for training, 7,088 for validation, and 7,089 for testing. Ordinary-app samples are randomly assigned across the three subsets within each location, so the testing subset contains only samples collected at Location 2.

\begin{table}[t]
\centering
\caption{LLMs and ordinary apps used in the data collection.}
\label{tab:dataset-b-configs}
\begin{tabularx}{\columnwidth}{@{}llX@{}}
\toprule
\textbf{Provider} & \textbf{Underlying model} & \textbf{Abbrev.} \\
\midrule
MiniMax  & MiniMax-M3        & MM-M3 \\
Alibaba  & DeepSeek-V4-Flash & Ali-DSV4F \\
Z.ai     & GLM-5             & Z-GLM5 \\
Kimi     & Kimi-K2.5         & K-K2.5 \\
DeepSeek & DeepSeek-V4-Flash & DS-DSV4F \\
DeepSeek & DeepSeek-V4-Pro   & DS-DSV4P \\
Alibaba  & Qwen3.5-Flash     & Ali-Q35F \\
Alibaba  & Qwen3.6-Plus      & Ali-Q36P \\
Alibaba  & Qwen3.7-Plus      & Ali-Q37P \\
\midrule
\end{tabularx}

\begin{tabularx}{\columnwidth}{@{}lX@{}}
\textbf{Category} & \textbf{Apps} \\
\midrule
Messaging    & WeChat, QQ, WhatsApp, Telegram, Snapchat \\
Social Media & Weibo, Facebook, Twitter, Reddit, Instagram \\
Video        & YouTube, TikTok, Netflix, Tencent Video, Bilibili, iQIYI \\
Music        & QQ Music, Apple Music, Kugou Music \\
Shopping     & Taobao, JD, PDD, Amazon, eBay, Walmart \\
\bottomrule
\end{tabularx}
\end{table}

\mypara{\textbf{Training and Testing}} We train all models on a separate server running Ubuntu 20.04 with Python 3.10, PyTorch 2.12.1, and CUDA 12.6, using a single NVIDIA RTX 3090 GPU.
Each traffic sample is encoded over $T=1024$ frame positions.
Overall, we train eleven models: one LightGBM detector, one deployment classifier, and nine deployment-specific task recognizers.
The detector is optimized using binary log loss.
The deployment classifier and the nine task recognizers are optimized with AdamW~\cite{loshchilov2019decoupled} for up to 80 epochs, using an initial learning rate of $2\times10^{-3}$, a weight decay of $3\times10^{-5}$, and cosine learning-rate decay.
The batch size is 128 sample records, with each original or augmented sample treated as one record.
For the task recognizers, the records are drawn from the expanded training set containing both original and augmented samples.
The task recognizers use $\lambda=0.02$, $\tau_c=0.05$, and $\rho=4$ in the joint objective.
All preprocessing statistics are computed from the training data and applied without modification to the validation and test data.
Early stopping with a patience of 12 epochs monitors the validation macro-F1, and the checkpoint achieving the highest validation macro-F1 is retained for testing.

\mypara{\textbf{Evaluation Metrics}}
We use the following metrics to evaluate the performance of \method{}.
\begin{itemize}[leftmargin=*]
\item \textit{Accuracy:} the ratio of the number of correctly classified samples to the total number of evaluated samples.
\item \textit{Macro-F1:} the unweighted average of the F1 scores computed separately for each class, where the F1 score is the harmonic mean of precision and recall.
\item \textit{Recall:} the ratio of the samples of a given class that are classified as that class.
\end{itemize}

\mypara{\textbf{Evaluation Protocol}}
In \emph{oracle} evaluation, we use the preceding stage's ground-truth label to isolate the current stage.
In \emph{cascaded} evaluation, we use the LLM label and predict the deployment label.
In \emph{end-to-end} evaluation, we predict both labels and count detector misses as downstream errors. LLM detection uses a balanced test subset of 198 LLM and 198 ordinary-app samples to prevent the 97.28\% LLM majority from distorting accuracy.
The deployment classifier and task recognizers use the full test set. The detector and deployment classifier use oracle, task recognizers cascaded, and Table~\ref{tab:overall-performance} end-to-end evaluation.
\subsection{Experimental Results}
\label{sec:results}

\begin{figure}[t]
\centering
\includegraphics[width=0.8\linewidth]{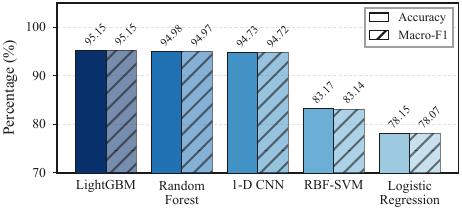}
\caption{LLM detector baseline comparison.}
\label{fig:llm-detector-baselines}
\end{figure}

\mypara{\textbf{Performance of LLM Detector}} We first compare the selected LightGBM detector with four representative classification models.
For this purpose, we construct Logistic Regression, Random Forest, a radial basis function support vector machine (RBF-SVM), and a one-dimensional convolutional neural network (1-D CNN) as baselines, and assess them using the same LLM and ordinary-app test samples.
To ensure a fair comparison, all methods are trained on identical training and validation data, and their performance is measured on the same test dataset. Fig.~\ref{fig:llm-detector-baselines} illustrates the performance comparison among the five methods.
The results show that LightGBM achieves the highest mean accuracy and macro-F1 score among the five methods.
Random Forest performs best among the baselines, attaining $94.98\%$ accuracy and $94.97\%$ macro-F1, while LightGBM surpasses it by only 0.17 and 0.18 percentage points, respectively.
The 1-D CNN ranks third, with $94.73\%$ accuracy and $94.72\%$ macro-F1, whereas Logistic Regression and RBF-SVM perform considerably worse, achieving only $78.15\%$ and $83.17\%$ accuracy, respectively. Given its highest mean accuracy and macro-F1, LightGBM is selected for LLM traffic detection.

\begin{figure}[t]
\centering
\includegraphics[width=\linewidth]{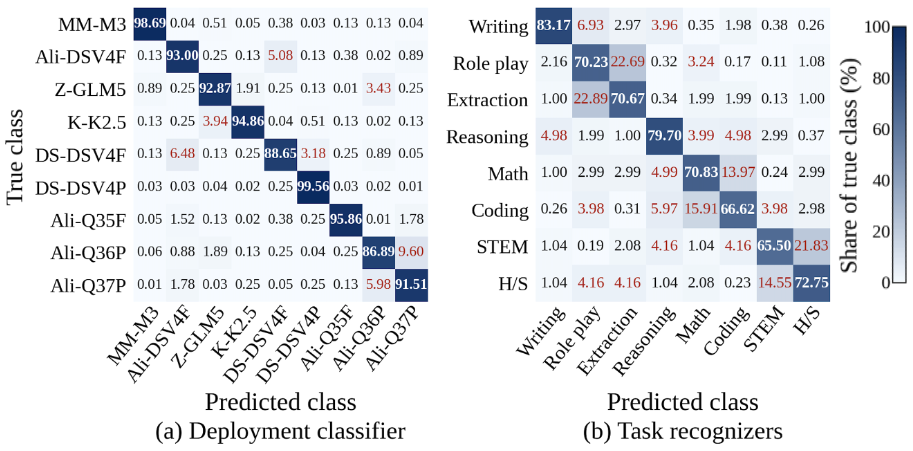}
\caption{Confusion matrices of (a) the deployment classifier and (b) all task recognizers. H/S denotes humanities and social sciences.}
\label{fig:config-confusion}
\end{figure}

\mypara{\textbf{Performance of Deployment Classifier}}
We evaluate the deployment classifier across nine LLM deployments. Fig.~\ref{fig:config-confusion}~(a) shows its confusion matrix on the test set, averaged across random seeds and normalized by the true class. Recall ranges from $86.89\%$ for Alibaba Qwen3.6-Plus to $99.56\%$ for DeepSeek-V4-Pro, with MiniMax-M3 and Alibaba Qwen3.5-Flash achieving $98.69\%$ and $95.86\%$, respectively. The largest confusion occurs between Alibaba Qwen3.6-Plus and Alibaba Qwen3.7-Plus, with $9.60\%$ and $5.98\%$ of samples mutually misclassified. Alibaba DeepSeek-V4-Flash and DeepSeek-hosted DeepSeek-V4-Flash exhibit mutual confusion rates of $6.48\%$ and $5.08\%$, while Z.ai GLM-5 and Kimi-K2.5 exhibit rates of $1.91\%$ and $3.94\%$. These pairs account for $56.8\%$ of all misclassified samples. Errors mainly occur between related models from the same provider or identical models deployed by different providers. The classifier achieves $93.94\%$ accuracy and $93.54\%$ macro-F1.

\mypara{\textbf{Performance of Task Recognizer}}
We assess all task recognizers on eight task categories. Fig.~\ref{fig:config-confusion}~(b) presents the resulting confusion matrix for the testing dataset, aggregated across all nine deployments and random seeds. Recall ranges from $65.50\%$ for STEM knowledge to $83.17\%$ for Writing, with Reasoning at $79.70\%$ and the other five categories spanning $66.62\%$ to $72.75\%$. The errors are concentrated in three pairs. Role play and Extraction are the most frequently confused with one another, as $22.69\%$ of Role play samples are classified as Extraction and $22.89\%$ of Extraction samples are classified as Role play. STEM knowledge and Humanities/social science exchange $21.83\%$ and $14.55\%$ of their samples, respectively, while Mathematics and Coding exchange $13.97\%$ and $15.91\%$. Together, these three pairs represent $51.2\%$ of all misclassified samples.

\begin{figure}[t]
\centering
\includegraphics[width=\columnwidth]{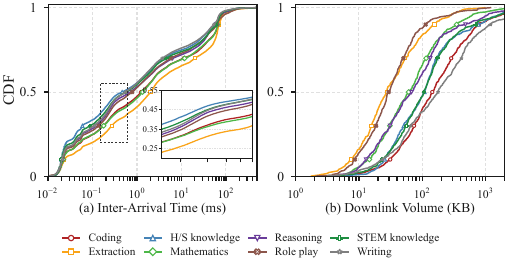}
\caption{Empirical CDFs of (a) the frame inter-arrival time and (b) the downlink volume per sample for the eight task categories, aggregated over all nine deployments.
The inset in (a) magnifies the 0.15--0.6 ms range.}
\label{fig:task-similarity}
\end{figure}

To explain these confusions, Fig.~\ref{fig:task-similarity} compares empirical CDFs of frame inter-arrival times and downlink volume across eight task categories. The left panel shows substantial overlap in marginal timing distributions, with the maximum pairwise Kolmogorov--Smirnov distance reaching only 0.17. The smallest distances are 0.033 between STEM knowledge and Humanities/social science and 0.032 between Mathematics and Coding. This suggests that timing provides discriminative information primarily through sequential rather than marginal patterns. The right panel shows greater separation in downlink volume, although STEM knowledge and Humanities/social science exhibit a distance of only 0.036, while Role play and Extraction have a distance of 0.074. Both pairs involve tasks that produce short, template-like responses. Although Mathematics and Coding differ considerably in downlink volume, with a distance of 0.279, their frame-size distributions remain highly similar, with a distance of 0.078. This suggests that their confusion stems from similar packet-size patterns rather than response length. Despite these confusions, the task recognizer achieves $65.12\%$ accuracy and $65.97\%$ macro-F1, indicating that task categories remain partially distinguishable using MAC-layer metadata.

\begin{table}[t]
\centering
\caption{Performance of task-recognition variants.}
\label{tab:routing-comparison}
\small
\setlength{\tabcolsep}{3pt}
\renewcommand{\arraystretch}{1.08}
\begin{tabular*}{\columnwidth}{@{\extracolsep{\fill}}ccc@{}}
\toprule
Setting & Accuracy (\%) & Macro-F1 (\%) \\
\midrule
Predicted Deployment & 65.12 & 65.97 \\
Known Deployment & 66.61 & 67.72 \\
Pooled Deployment & 50.57 & 51.37 \\
\bottomrule
\end{tabular*}
\end{table}

\mypara{\textbf{Effect of Deployment Routing}}
We next quantify the impact of deployment routing on LLM task recognition. Specifically, we compare three settings on the same testing samples: routing each sample by its predicted deployment, routing it by its known deployment label, and predicting the task without routing, using a single recognizer trained on the combined data of all nine deployments. Table~\ref{tab:routing-comparison} presents the results. Routing by the known deployment attains $66.61\%$ accuracy and $67.72\%$ macro-F1, and routing by the predicted deployment attains $65.12\%$ and $65.97\%$, whereas the pooled recognizer declines to $50.57\%$ and $51.37\%$.
Substituting predicted deployment routing with true-deployment routing improves accuracy and macro-F1 by 1.49 and 1.75 percentage points, respectively.
Replacing the nine deployment-specific task recognizers with a single pooled recognizer reduces accuracy and macro-F1 by 14.55 and 14.60 percentage points, respectively, substantially exceeding the degradation attributable to deployment-routing errors.
These findings suggest that the features distinguishing task categories are intertwined with those introduced by the serving deployment.
Consequently, pooling the nine deployments combines two sources of variation within one feature space.
Deployment routing largely alleviates this entanglement by assigning each sample to a recognizer exposed to traffic from only one deployment, thereby modeling a single feature distribution rather than a mixture.
The preceding results confirm the effectiveness of this routing mechanism.

\begin{figure}[t]
\centering
\includegraphics[width=0.9\linewidth]{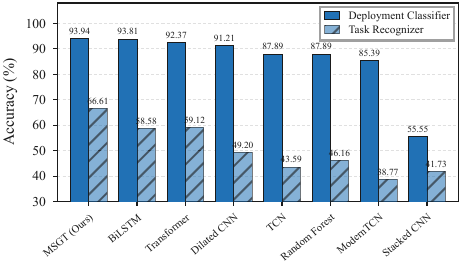}
\caption{Performance of different feature encoders.}
\label{fig:encoder-baselines}
\end{figure}

\mypara{\textbf{Comparison with Baseline Encoders}}
We next evaluate the MSGT encoder against other encoder architectures frequently employed in LLM traffic analysis.
Specifically, we use the architectures implemented in seven traffic-analysis methods: the bidirectional long short-term memory (BiLSTM) encoder~\cite{graves2005framewise}, the Transformer encoder~\cite{vaswani2017attention}, the ModernTCN encoder~\cite{luo2024moderntcn}, the dilated CNN from Var-CNN~\cite{bhat2019varcnn}, the temporal convolutional network (TCN) from Tik-Tok~\cite{rahman2020tiktok}, the random forest employed by k-FP~\cite{hayes2016kfingerprinting}, and the eight-layer stacked CNN from Deep Fingerprinting~\cite{sirinam2018deep}.
For the deployment classifier, we substitute MSGT with each baseline architecture separately, then retrain and evaluate the resulting classifier using the same procedure.
For the task recognizer, we replace MSGT in each of the nine deployment-specific task recognizers with the corresponding baseline architecture, and train and evaluate these recognizers on samples with known deployment labels. As shown in Fig.~\ref{fig:encoder-baselines}, all baselines except the stacked CNN achieve performance comparable to MSGT for deployment classification, with the largest and smallest differences being 8.55 percentage points for ModernTCN and 0.13 percentage points for BiLSTM, respectively.
The benefit of MSGT is more pronounced for task recognition, where it surpasses the strongest baseline, the Transformer encoder, by 7.49 percentage points.
This result is attributable to task categories being primarily distinguished by fine-grained, multi-scale variations in frame size and timing, which can be captured by the multi-scale gated design, while deployments are differentiated mainly by coarse traffic-volume and frame-size statistics that most encoder architectures can already represent.
These findings confirm the effectiveness of the MSGT encoder used in TokenSniffer.

\mypara{\textbf{Overall Performance}} Having characterized the three stages separately, we now evaluate their stage-wise and cascaded performance. In the cascade, the detector gates the input, and its decision determines whether a sample proceeds to the deployment classifier, whose predicted deployment selects the corresponding task recognizer. We use the test set to evaluate the three inference stages under two settings. Specifically, the detector is evaluated on a balanced subset containing 198 LLM and 198 ordinary-app samples, while the deployment classifier and task recognizer are evaluated through the cascade on all 7,089 genuine LLM test samples. As shown in Table~\ref{tab:overall-performance}, the first row reports the detector's standalone performance, whereas the second and third rows propagate predicted labels through the cascade. Detection misses and incorrect deployment predictions are counted as errors in subsequent stages. Ordinary-app false positives are excluded from the downstream evaluation. As reported in Table~\ref{tab:overall-performance}, the LLM detector attains $95.15\%$ accuracy and $95.15\%$ macro-F1, while the deployment classifier reaches $89.36\%$ accuracy and $89.05\%$ macro-F1. For task recognition, \method{} achieves $61.94\%$ accuracy and $62.68\%$ macro-F1 when each sample is routed according to its predicted deployment. Task recognition is more challenging because distinguishing task categories requires finer-grained traffic patterns than those needed for LLM detection and deployment identification. These findings demonstrate the effectiveness of \method{} in the evaluated held-out location and wireless-NIC setting.

\begin{table}[t]
\centering
\caption{Stage-wise and Cascaded Performance.}
\label{tab:overall-performance}
\small
\setlength{\tabcolsep}{4pt}
\renewcommand{\arraystretch}{1.08}
\begin{tabular*}{\columnwidth}{@{\extracolsep{\fill}}lcc@{}}
\toprule
Stage & Accuracy (\%) & Macro-F1 (\%) \\
\midrule
LLM Usage Detection & 95.15 & 95.15 \\
Deployment Classification & 89.36 & 89.05 \\
Task Recognition & 61.94 & 62.68 \\
\bottomrule
\end{tabular*}
\end{table}

\begin{figure}[t]
\centering
\includegraphics[width=0.9\linewidth]{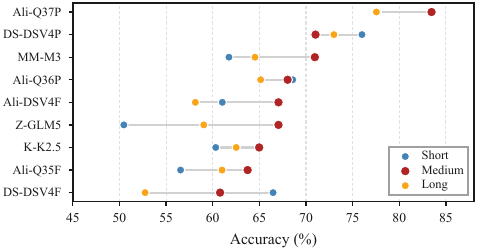}
\caption{Task-recognition accuracy across prompt-length groups.}
\label{fig:prompt-length-metrics}
\end{figure}

\subsection{Impact Factors}

\mypara{\textbf{Impact of Prompt Length}}
We investigate whether task-recognition accuracy changes as a function of prompt length.
We measure the length of each distinct prompt in the training partition in characters and set the cutoffs to the empirical 33rd and 67th percentiles.
The resulting cutoffs are 54 and 185 characters, respectively.
These cutoffs are determined prior to evaluation and divide the held-out prompt groups in the testing dataset into Short, Medium, and Long groups.
To separate the effect of prompt length from deployment-routing errors, each testing sample is evaluated with the task recognizer associated with its true model deployment.

Fig.~\ref{fig:prompt-length-metrics} presents task-recognition accuracy across nine deployments.
Two findings emerge.
First, the effect of prompt length is non-monotonic: the Medium group achieves the highest accuracy in six of nine deployments and has the highest mean, while the Long group achieves the highest accuracy in none and the lowest in four.
Thus, both shorter and substantially longer prompts are, on average, less accurate than prompts of moderate length.
For instance, Alibaba Qwen3.7-Plus achieves $83.46\%$ accuracy for the Medium group, compared with $77.66\%$ and $77.55\%$ for the Short and Long groups, respectively.
Second, this impact varies across deployments: the best-to-worst gap between length groups is under 5 percentage points in three deployments but exceeds 13 percentage points in two, ranging from 3.44 percentage points for Alibaba Qwen3.6-Plus to 16.58 percentage points for Z.ai GLM-5.
The unweighted means are $64.31\%$, $68.56\%$, and $63.74\%$ for the Short, Medium, and Long groups, respectively.
These findings show that prompt length affects task-recognition accuracy to a deployment-specific degree, while the performance level remains consistent.

\begin{table}[t]
\centering
\caption{Impact of background apps on DS-DSV4F.}
\label{tab:background-apps}
\footnotesize
\setlength{\tabcolsep}{3pt}
\renewcommand{\arraystretch}{1.15}
\begin{tabular*}{\columnwidth}{@{\extracolsep{\fill}}>{\raggedright\arraybackslash}m{0.25\columnwidth}>{\centering\arraybackslash}m{0.11\columnwidth}>{\centering\arraybackslash}m{0.13\columnwidth}>{\centering\arraybackslash}m{0.16\columnwidth}>{\centering\arraybackslash}m{0.12\columnwidth}>{\centering\arraybackslash}m{0.13\columnwidth}@{}}
\toprule
Stage & Metric & Original & \shortstack{Apple Music} & Twitter & YouTube \\
\midrule
LLM Detector & Recall & 95.36 & 89.72 & 90.96 & 93.61 \\
Deployment Classifier & Recall & 88.69 & 88.64 & 87.89 & 88.31 \\
Task Recognizer & Accuracy & 61.36 & 45.61 & 37.46 & 39.14 \\
\bottomrule
\end{tabular*}
\end{table}

\begin{figure}[t]
\centering
\includegraphics[width=\linewidth]{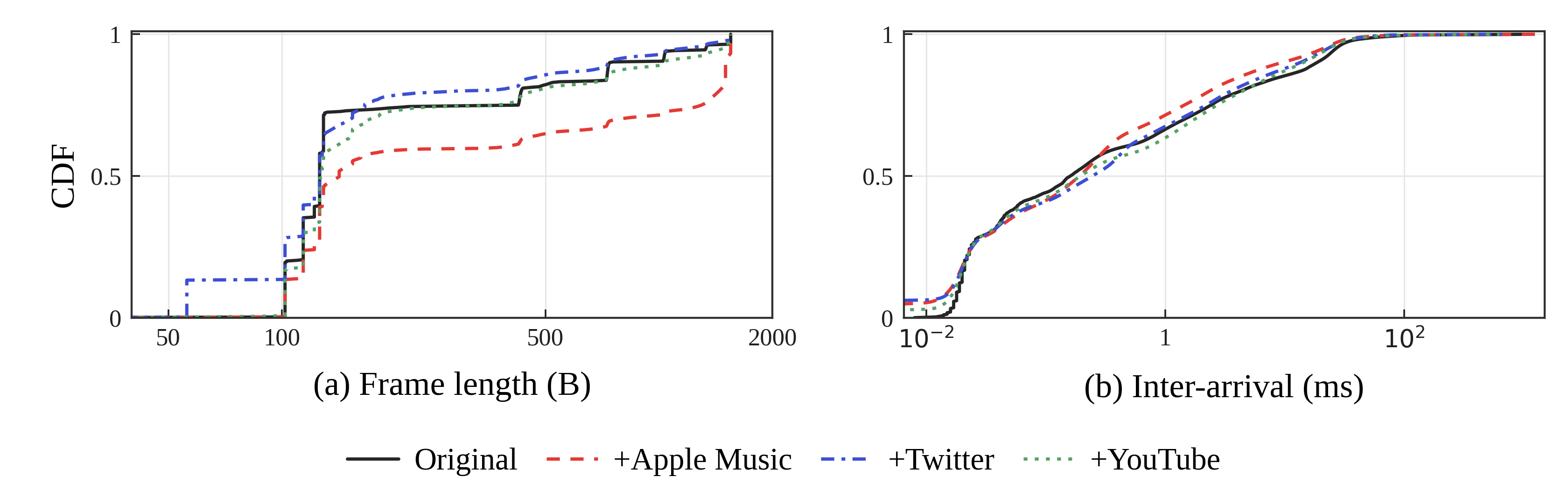}
\caption{Impact of background apps. CDFs of (a) frame length and (b) inter-arrival time under the four conditions.}
\label{fig:background-apps}
\end{figure}

\mypara{\textbf{Impact of Background Apps}}
We examine how background-app traffic affects the three inference stages, using DeepSeek-V4-Flash as the target deployment. We reuse the test prompts and collect wireless traces while Apple Music, Twitter, or YouTube runs concurrently with LLM interactions, testing one application at a time. The original DS-DSV4F test samples serve as the reference condition. Since all test samples correspond to DS-DSV4F sessions, we report target-class recall for the detector and deployment classifier, as shown in Table~\ref{tab:background-apps}. Compared with the original condition, LLM detection recall drops by 5.64, 4.40, and 1.75 percentage points with Apple Music, Twitter, and YouTube, respectively, while deployment recall decreases by only 0.05, 0.80, and 0.38 points. Task recognition is more affected, with drops of 15.75, 23.90, and 22.22 points, respectively. To examine the impact on LLM traffic features, Fig.~\ref{fig:background-apps} presents the empirical CDFs of frame length and inter-arrival time. As shown in Fig.~\ref{fig:background-apps}~(a), the frame-length CDFs retain the same support and sharp increase at 100–150 B, with only a slight shift toward longer frames in the $150$--$1000$\,B range. Fig.~\ref{fig:background-apps}~(b) shows that the inter-arrival-time CDFs nearly overlap, indicating that background traffic has little effect on LLM response pacing. Thus, background traffic affects the three inference stages to different extents but leaves the underlying LLM features largely observable.

\begin{figure}[t]
\centering
\includegraphics[width=\columnwidth]{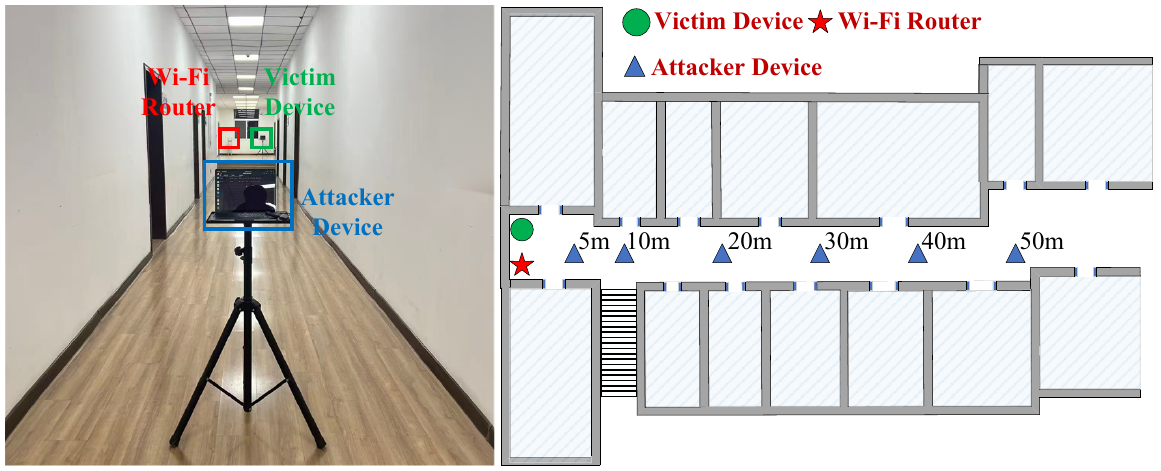}
\caption{Experiments under different attacker distances in a corridor.}
\label{fig:setup-distance}
\end{figure}

\begin{figure}[t]
\centering
\includegraphics[width=\columnwidth]{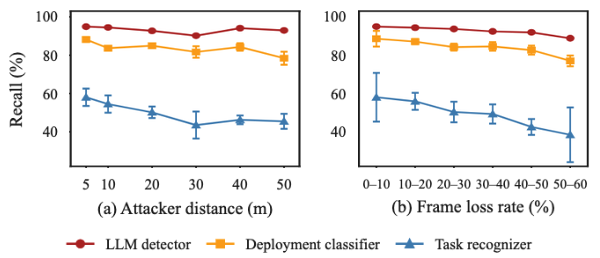}
\caption{Impact of the attacker distance and of frame loss. Error bars show one standard deviation across the five training seeds.}
\label{fig:distance-results}
\end{figure}

\mypara{\textbf{Impact of Attacker Distance}}
We next investigate how the attacker distance affects TokenSniffer. We place the attacker device at $5$, $10$, $20$, $30$, $40$, and $50$\,m from the router in the corridor of Fig.~\ref{fig:setup-distance}, capture the LLM and ordinary-app traffic at each position, and reuse the models trained on the original training dataset. As shown in Fig.~\ref{fig:distance-results}~(a), all three stages degrade with distance. LLM detection is the most robust stage: its recall decreases from $94.90\%$ at $5$\,m to $92.94\%$ at $50$\,m, a drop of 1.96 percentage points, and remains above $90\%$ at every position. The deployment classifier degrades faster, from $88.24\%$ to $78.43\%$, a drop of 9.81 percentage points. Task recognition degrades faster still, from $58.04\%$ to $45.49\%$ in recall and from $44.87\%$ to $33.11\%$ in macro-F1, drops of 12.55 and 11.76 percentage points, respectively. This ordering reflects feature granularity: coarse downlink-share and frame-size statistics remain distinguishable under weak signals, whereas fine-grained length and timing patterns degrade more readily. Thus, task recognition, rather than LLM detection, limits TokenSniffer's effective range.

\mypara{\textbf{Impact of Frame Loss}}
We further investigate how the completeness of the capture affects TokenSniffer. We group the DS-DSV4F test sessions collected in the corridor by the frame loss rate and report the recall of each inference stage across six frame-loss-rate groups. Capture completeness is evaluated over the monitor's observation interval. Unicast quality-of-service frames use 12-bit sequence numbers, with a separate sequence space for each combination of transmitter, receiver, and traffic identifier.
Retransmissions retain the original number. We unwrap numbers modulo 4096 relative to the running maximum, count each position once, and bound each segment by its first and last observed values.
Missing positions within these bounds determine the loss rate. The estimate covers record completeness, with total transmissions and receiver loss outside its scope.
Bin differences may also reflect differing sessions. The bins represent measured capture loss, not simulated drops, and contain 145, 64, 43, 26, 14, and 12 samples, respectively.
Fig.~\ref{fig:distance-results}~(b) presents the results. All three stages decline with the loss rate: LLM detection falls from $94.97\%$ in the $0$--$10\%$ bin to $88.86\%$ in the $50$--$60\%$ bin, the deployment classifier from $88.62\%$ to $77.05\%$, and task recognition from $58.06\%$ to $38.46\%$. Task recognition is again the most sensitive stage, losing 19.60 percentage points across the range, against 11.57 for the deployment classifier and 6.11 for the detector. Even in the $50$--$60\%$ bin, \method{} still attains $88.86\%$ detection recall, $77.05\%$ deployment recall, and $38.46\%$ task recall, which is well above the $12.5\%$ chance level of the eight task categories and indicates that the system degrades gracefully rather than failing outright.

\section{Related Work}
\label{sec:related_work}

\mypara{Traditional Traffic Analysis}
Encrypted traffic analysis identifies applications and user activities from observable communication patterns.
Website fingerprinting shows that statistical and learned representations identify visited websites~\cite{hayes2016kfingerprinting,sirinam2018deep}, and Taylor et al. extend application inference to encrypted smartphone traffic, examining how fingerprints vary across devices, application versions, and collection times~\cite{taylor2017robust}.
Wireless traffic analysis reaches the MAC layer: MACPrint identifies mobile apps and in-app actions from passively captured Wi-Fi frames by selecting an action classifier according to the predicted application label~\cite{yang2024macprint}, and U-Print uses the app and action sequences to characterize usage patterns and identify users~\cite{huang2025uprint}.
However, these works infer applications, actions, or identities, and none of them considers the task category of an LLM interaction or its dependence on the model deployment.

\mypara{Information Leakage from LLM Traffic} Encrypted LLM traffic reveals user interactions. Weiss et al. reconstruct response fragments from streamed token lengths~\cite{weiss2024prompt}, while PromptEcho extends length-based analysis to merged token groups for response reconstruction and topic inference~\cite{li2026length}. Timing-based studies infer conversation properties from inference latency~\cite{carlini2024remote} or output-token counts~\cite{zhang2024time}. Whisper Leak identifies sensitive topics using packet sizes and inter-packet timings~\cite{mcdonald2025whisper}. Inter-token timing enables LLM fingerprinting~\cite{alhazbi2025rhythm}, while agent workflow patterns reveal agent identities and user attributes~\cite{zhang2025agentprint}. However, these studies target individual inference tasks rather than jointly identifying LLM usage, model deployment, and task category. In contrast, we infer all three from encrypted 802.11 frames, accounting for ordinary-app false positives and deployment-routing errors.

\mypara{Traffic Augmentation and Contrastive Learning} Traffic augmentation improves representation learning for encrypted traffic. Rosetta uses TCP-aware augmentation and self-supervised learning to address packet-length variations~\cite{xie2023rosetta}, while Finamore et al. confirm the benefits of augmentation and contrastive learning but report degradation under dataset shift~\cite{finamore2023replication}. Supervised contrastive learning aligns same-class samples and separates different classes~\cite{khosla2020supervised}. In contrast, we augment wireless frame sequences through inter-frame timing perturbation, frame dropout, and observation-window shifts. Our weighted contrastive objective distinguishes two positive-pair types: original and augmented samples from the same capture, and samples from different captures sharing a task label. Separate loss weights control their contributions.

\section{Discussion}
\label{sec:discussion}

\mypara{\textbf{Limitations}} Our work makes two design choices that define its inference scope. First, we focus on coarse-grained task inference rather than prompt or response reconstruction, demonstrating that semantically limited wireless metadata can reveal users' LLM activities without exposing interaction content. Second, instead of pursuing a universal classifier across heterogeneous deployments, we adopt deployment-specific task recognizers to capture deployment-dependent traffic patterns. Although this requires separate recognizers for different deployments, it outperforms a pooled classifier, demonstrating the value of deployment-aware specialization. Both decisions are limited by the evaluation setup: LLM outputs are streamed at a temperature of 1.0 with thinking mode disabled, and all measurements are collected from a single AP on one 2.4 GHz channel in a single corridor.
Consequently, non-streamed outputs, other access points, frequency bands, and environments are not evaluated.
Future research will investigate more granular inference and extend this framework to broader, evolving model deployments and experimental and environmental conditions.

\mypara{\textbf{Countermeasures}}
To mitigate Wi-Fi MAC-layer fingerprinting attacks like \method{}, three classes of countermeasures can be considered. \textit{(i) Size obfuscation:} frame padding can make transmitted frame lengths more uniform, reducing the distinguishability of frame-size distributions, while fragmentation splits large frames into smaller transmitted units and alters the observed size distribution. These mechanisms may incur additional protocol overhead and reduce transmission efficiency. \textit{(ii) Granularity reduction:} token batching combines multiple generated tokens into larger transmission units, reducing the granularity of frame-length and timing patterns, but potentially increasing response latency. \textit{(iii) Timing randomization:} traffic shaping adjusts transmission schedules to obscure inter-frame timing patterns, while dummy-frame injection adds cover traffic to mask actual transmission activity. These mechanisms may increase latency, bandwidth consumption, and energy costs, and artificially generated traffic may be detected by anomaly-based systems. Evaluating these countermeasures and their residual leakage remains future work.

\section{Conclusion}
\label{sec:conclusion}
This paper presents \method{}, a passive attack that detects LLM usage, identifies model deployments, and recognizes task categories from encrypted Wi-Fi traffic. Through theoretical and experimental analysis, we show that LLM services imprint their response-chunking policies on frame lengths and their sending pacing on frame inter-arrival times, leaving distinguishable fingerprints despite MAC-layer encryption. \method{} first employs LightGBM to distinguish LLM traffic from ordinary applications, then uses a multi-scale gated temporal encoder with masked attention pooling to identify model deployments, and finally routes each detected sample to the corresponding deployment-specific task recognizer. To improve task recognition, we combine sample augmentation with a joint objective of cross-entropy and weighted supervised contrastive losses. We train \method{} on 70,884 LLM sessions covering nine model deployments and evaluate it on an independently collected test set. Under the reported evaluation protocol, the LLM usage detector achieves a macro-F1 of 95.15\% on the balanced detection test subset. On genuine LLM test sessions, the cascaded deployment classifier and task recognizer achieve macro-F1 scores of 89.05\% and 62.68\%, respectively. In the task-recognition-stage evaluation, the deployment-specific design achieves 65.97\% macro-F1, outperforming a pooled recognizer by 14.60 percentage points. These findings demonstrate that encrypted Wi-Fi traffic retains sufficient information to reveal users' LLM usage, model deployments, and task categories.

\section*{Ethics Considerations}

Our work develops a passive side-channel attack, TokenSniffer, that infers users' LLM usage, model deployments, and task categories from encrypted Wi-Fi traffic. We consider the following three ethical aspects of this research: the potential harm caused by publishing the attack, measures to mitigate these risks, and responsible disclosure.

\mypara{\textbf{Potential Harm and Benefit Analysis}} The publication of TokenSniffer may enable malicious observers within Wi-Fi radio range to infer users' LLM activities without accessing their devices, joining their networks, or decrypting their communications. Such information could reveal users' professional interests, ongoing activities, and usage patterns, potentially facilitating user profiling, targeted social engineering, or other privacy-invasive practices. In particular, identifying the model-provider deployment and task category may expose information that users do not intend to disclose. However, TokenSniffer does not recover the actual prompts or responses. We believe that publishing this work provides important security benefits by exposing an overlooked privacy risk in encrypted wireless communications and helping users, LLM providers, and network operators better understand the limitations of existing encryption protections. Weighing these considerations, we believe that the benefits of identifying and documenting this side channel outweigh the potential risks of publication, particularly when accompanied by appropriate risk-mitigation measures.

\mypara{\textbf{Risk Mitigation and Prevention}} This study was reviewed and approved by our Institutional Review Board. We take measures to limit potential harm in both the short and long term. All experiments were conducted in a controlled environment using researcher-operated devices, a dedicated Wi-Fi access point, and publicly available prompts from LMSYS-Chat-1M. Before replaying them to commercial services, we screened the sampled prompts for residual personal information and excluded any such prompt. No external participants or uninvolved users' private communications were involved. The attack operates passively, without traffic decryption, packet injection, network access, or disruption of communications. We also avoid releasing raw wireless captures and device identifiers.
Any shared experimental artifacts are restricted to derived traffic features and corresponding labels. In the short term, these measures limit the exposure of sensitive data and prevent the released artifacts from containing raw communication traces. In the long term, we discuss three potential countermeasure categories: frame-size obfuscation, token batching, and traffic shaping. These mechanisms can reduce the distinguishability of frame-length and timing patterns, thereby mitigating the identified leakage. These options for LLM providers and wireless system designers remain to be evaluated.

\mypara{\textbf{Disclosure and Notification}} This study identifies a general side channel arising from observable IEEE 802.11 MAC-layer metadata rather than a vulnerability in a specific LLM service, provider, or wireless implementation. We do not exploit or compromise any particular service or infrastructure. Therefore, no provider-specific vulnerability disclosure or notification process was initiated. Instead, we report the underlying privacy risk, characterize its potential impact, and discuss possible mitigation strategies to inform the design of more privacy-preserving wireless LLM services.

\bibliographystyle{IEEEtran}
\bibliography{references}

\section*{Appendix A. Ablation Study}
\label{sec:ablation}

We ablate the task recognizers along three dimensions: training objective, sample augmentation, and input features. We examine eight variants under the same training and testing configurations as the nine full task recognizers. The full task recognizer combines cross-entropy and weighted SupCon, uses original samples and three augmented versions, and takes direction, frame length, and timing as input features. Table~\ref{tab:unified-ablation} reports the results, with each value accompanied by its difference from the full task recognizer.

\begin{table}[htbp]
\centering
\caption{Ablation study on the task recognizers.}
\label{tab:unified-ablation}
\footnotesize
\setlength{\tabcolsep}{4pt}
\begin{tabularx}{\columnwidth}{@{}>{\raggedright\arraybackslash}Xcc@{}}
\toprule
Setting & Accuracy (\%) & Macro-F1 (\%) \\
\midrule
\textbf{Full Task Recognizers} & \textbf{65.12} & \textbf{65.97} \\
\midrule
\multicolumn{3}{@{}l}{\emph{Training Objective}} \\
Cross-Entropy & 64.15 ($\boldsymbol{\downarrow}$\textbf{0.97}) & 64.94 ($\boldsymbol{\downarrow}$\textbf{1.03}) \\
Cross-Entropy + Vanilla SupCon & 64.36 ($\boldsymbol{\downarrow}$\textbf{0.76}) & 65.24 ($\boldsymbol{\downarrow}$\textbf{0.73}) \\
\midrule
\multicolumn{3}{@{}l}{\emph{Sample Augmentation}} \\
w/o Timing Jitter & 63.35 ($\boldsymbol{\downarrow}$\textbf{1.77}) & 64.14 ($\boldsymbol{\downarrow}$\textbf{1.83}) \\
w/o Frame Dropout & 62.71 ($\boldsymbol{\downarrow}$\textbf{2.41}) & 63.60 ($\boldsymbol{\downarrow}$\textbf{2.37}) \\
w/o Subsequence Sliding & 62.25 ($\boldsymbol{\downarrow}$\textbf{2.87}) & 62.96 ($\boldsymbol{\downarrow}$\textbf{3.01}) \\
\midrule
\multicolumn{3}{@{}l}{\emph{Input Feature}} \\
w/o Direction & 63.64 ($\boldsymbol{\downarrow}$\textbf{1.48}) & 64.43 ($\boldsymbol{\downarrow}$\textbf{1.54}) \\
w/o Frame Length & 61.32 ($\boldsymbol{\downarrow}$\textbf{3.80}) & 61.13 ($\boldsymbol{\downarrow}$\textbf{4.84}) \\
w/o Timing & 46.45 ($\boldsymbol{\downarrow}$\textbf{18.67}) & 47.42 ($\boldsymbol{\downarrow}$\textbf{18.55}) \\
\bottomrule
\end{tabularx}
\end{table}

\mypara{\textbf{Training Objective}}
With identical training samples and backbones, we compare three objectives: cross-entropy alone, cross-entropy with vanilla SupCon, and cross-entropy with the proposed weighted contrastive objective. Cross-entropy alone achieves $64.15\%$ accuracy and $64.94\%$ macro-F1, while vanilla SupCon improves them to $64.36\%$ and $65.24\%$, respectively. Our task recognizer further improves accuracy by 0.97 and 0.76 percentage points and macro-F1 by 1.03 and 0.73 percentage points over these two baselines, respectively. These results demonstrate the benefit of contrastive supervision and the additional gain from differentiating same-capture and cross-capture positive pairs.

\mypara{\textbf{Sample Augmentation}}
We evaluate each augmentation technique by removing it individually and measuring the resulting test performance. As shown in Table~\ref{tab:unified-ablation}, removing subsequence sliding causes the largest decline, reducing accuracy to $62.25\%$. Removing frame dropout and timing jitter yields accuracies of $62.71\%$ and $63.35\%$, representing decreases of 2.41 and 1.77 percentage points, respectively. Overall, all three transformations contribute to task recognition, with subsequence sliding having the greatest impact.

\mypara{\textbf{Input Features}}
We examine the contributions of Wi-Fi MAC-layer features to task recognition.
Removing timing features causes the largest performance drop, reducing accuracy from $65.12\%$ to $46.45\%$ and macro-F1 from $65.97\%$ to $47.42\%$, corresponding to decreases of 18.67 and 18.55 percentage points, respectively.
Removing frame length and direction reduces accuracy to $61.32\%$ and $63.64\%$, respectively.
These results identify timing as the most influential feature, while frame length and direction provide complementary information.
The accuracy without timing further indicates that task recognition remains feasible using the other MAC-layer features.

\section*{Appendix B. Open Science}
We are dedicated to conducting research that is open and reproducible.
To enable others to validate \method{} and extend it, we provide the source code for all three inference stages as a publicly accessible artifact.

\mypara{\textbf{Artifact Availability}}
The artifact is deposited on Zenodo at \url{https://zenodo.org/records/24283298} and is distributed under the Creative Commons Attribution 4.0 license.

\mypara{\textbf{Artifact Description}}
The released package includes a \texttt{code/} directory containing three components that correspond to the pipeline, each accompanied by its own \texttt{requirements.txt}:
(i) \texttt{llm\_detection} provides the LightGBM detector, frame preprocessing, data partitioning, and scripts for training, evaluation, and repeated runs.
(ii) \texttt{deployment\_classifier} provides the multi-scale gated temporal encoder with masked attention pooling, the training configuration, and entry points for data preparation, training, and prediction.
(iii) \texttt{task\_recognition} provides the deployment-specific task recognizers, the three augmentation techniques, the weighted supervised contrastive objective, and the training configurations for the nine deployments.
A \texttt{README.md} describes the input format, task labels, required directory structure, and commands used for training and evaluation.

\mypara{\textbf{Data Availability}}
We do not distribute the raw wireless captures or session traces because they include the MAC addresses and timing information of the participating device and are not covered by our institutional review protocol.
The prompts originate from the public LMSYS-Chat-1M dataset, and the README documents the record format, enabling other groups to construct comparable traces.

\mypara{\textbf{Reproducibility Statement}}
Alongside this paper, the released code and configuration files encompass the complete pipeline, covering frame preprocessing through the training and evaluation of all three stages using the splits and seeds employed in our experiments.

\end{document}